\documentclass[aps,prb,reprint,twocolumn,superscriptaddress,longbibliography,nofootinbib]{revtex4-2}

\usepackage{amsmath,amssymb}
\usepackage{graphicx}
\usepackage[colorlinks=true,citecolor=blue,linkcolor=blue,urlcolor=blue]{hyperref}

\begin{document}

\title{Pairing-induced anisotropy of interlayer magnetic exchange in a Rashba bilayer}

\author{Yufei Zhu}
\email{zyfphy@gmail.com}
\affiliation{Wilczek Quantum Center, Shanghai Institute for Advanced Studies, Shanghai 201315, China}
\affiliation{Shanghai Branch, Hefei National Laboratory, Shanghai 201315, China}
\affiliation{Department of Physics and MacDiarmid Institute for Advanced Materials and Nanotechnology, University of Otago, P.O. Box 56, Dunedin 9054, New Zealand}

\date{\today}

\begin{abstract}
In a spin-singlet superconductor with spin-rotation symmetry, a common rotation of two impurity moments coupled isotropically to the electron spins leaves their exchange energy unchanged. In an unbiased bilayer with opposite Rashba couplings and spin-conserving hopping, the normal-state RKKY interaction between moments at inversion-related sites on opposite layers is likewise isotropic. At equal pairing amplitude, the staggered intralayer singlet ($A_{2u}$) and the interlayer triplet ($A_{1u}$) have identical quasiparticle spectra and normal blocks of the superconducting Green's function. The normal interlayer blocks are proportional to the identity in spin space, so only the anomalous blocks contribute to exchange anisotropy at second order in the local exchange coupling $J_{\rm K}$. Rotating two parallel in-plane moments from their separation axis to the transverse direction costs no energy in the uniform intralayer singlet ($A_{1g}$). A nonzero hopping-induced transverse triplet amplitude favors the radial orientation in $A_{2u}$, and a nonzero radial triplet amplitude favors the transverse orientation in $A_{1u}$. In the full two-band Dirac model, the second-order energy change for this rotation in $A_{2u}$ is $-(t_{\perp}/\mu)^{2}$ times that in $A_{1u}$. This squared ratio of hopping to chemical potential is their common normalized Fermi-surface superconducting fitness. Without hopping, both intralayer states give zero interlayer interaction to all orders in $J_{\rm K}$ for a fixed mean-field host. In $A_{1u}$, pairing alone mediates exchange, and we derive its long-distance second-order tensor and range function.
\end{abstract}

\maketitle

\section{Introduction}
\label{sec:introduction}

In normal metals, conduction electrons mediate the Ruderman-Kittel-Kasuya-Yosida (RKKY) interaction between local moments~\cite{Ruderman1954,Kasuya1956,Yosida1957}. In a spin-singlet superconductor with spin-rotation symmetry, the anomalous Green's function also enters the static spin susceptibility, so Cooper pairing changes the strength and range of the exchange while preserving spin isotropy~\cite{Aristov1997,Galitski2002}. In $p$-wave triplet superconductors, the spin structure of the Cooper pairs can give the RKKY interaction an Ising component~\cite{Ouassou2024}. For two impurities in a conventional superconductor, hybridization of bound states close to midgap enhances antiferromagnetic exchange~\cite{Yao2014}. In layered systems, tunneling between conducting layers can mediate exchange between neighboring magnetic layers~\cite{Koshelev2019}. The layer structure of the pairing potential, such as equal or opposite intralayer singlet gaps, becomes relevant when inversion exchanges two locally noncentrosymmetric layers~\cite{Nakosai2012,Yoshida2012}. In $\mathrm{CeRh}_{2}\mathrm{As}_{2}$, for example, the Ce sites lack local inversion symmetry and a field along the $c$ axis drives a transition between two superconducting phases~\cite{Khim2021}.

In a layered superconductor with alternating Rashba coupling, the relative magnitudes of the in-plane and out-of-plane bulk spin susceptibilities depend on the pairing state~\cite{Skurativska2021}. A magnetic impurity probes the local pairing state through the Yu-Shiba-Rusinov states it can bind~\cite{Yu1965,Shiba1968,Rusinov1969,Salkola1997,Balatsky2006}. In a rotationally symmetric Rashba bilayer, a single impurity site on one layer defines no in-plane reference axis, so its bound-state energies do not depend on the in-plane moment direction. Within the leading single-band approximation, the single-impurity bound-state energies in either the staggered intralayer singlet ($A_{2u}$) or the interlayer triplet ($A_{1u}$) state are also independent of the polar angle~\cite{Zhu2023}. A second impurity site on the opposite layer establishes an in-plane separation axis. In the corresponding unbiased normal bilayer the interlayer exchange is isotropic~\cite{Shiranzaei2017}. Does superconductivity give two parallel in-plane moments a preferred orientation relative to this direction?

We calculate the change in free energy as two parallel in-plane moments turn together from their separation axis to the transverse direction. At equal pairing amplitude, the quasiparticle spectra, the normal blocks of the superconducting Green's function, and the normalized Fermi-surface superconducting fitness are identical in $A_{2u}$ and $A_{1u}$. Each isolated impurity has the same free energy in the two orientations. At second order in the local exchange coupling, the normal blocks also give the same interlayer exchange energy in both configurations. When nonzero, the hopping-induced transverse triplet amplitude in the staggered spin-singlet state $A_{2u}$ raises the energy upon rotation and the radial triplet amplitude in $A_{1u}$ lowers it, while the uniform intralayer singlet ($A_{1g}$) leaves the two orientations degenerate. In the Dirac bilayer, the two triplet amplitudes share a radial integral weighted by $t_{\perp}$ and $\mu$, so their common fitness sets the ratio of these energy changes. Without hopping, the two-impurity determinant gives zero interlayer interaction for both intralayer states to all orders in the local exchange coupling for a fixed mean-field host. The $A_{1u}$ pairing still mediates interlayer exchange through the anomalous Green's function, and we obtain its long-distance second-order tensor and range function analytically.

The paper is organized as follows. Section~\ref{sec:model} introduces the bilayer and its three local pairing states, and Sec.~\ref{sec:interaction} derives the two-impurity interaction. Section~\ref{sec:selection} establishes the all-order selection rule at $t_{\perp}=0$ and shows that the normal blocks of the superconducting Green's function coincide in $A_{2u}$ and $A_{1u}$ at arbitrary hopping. Section~\ref{sec:spin-exchange} gives the full two-band exchange tensor and compares the three states at finite hopping. Section~\ref{sec:limits} derives the long-distance single-band limit for $A_{1u}$ at zero hopping. Section~\ref{sec:discussion} discusses the normal-state dispersion and moments coupled to different layers or orbitals.

\section{Rashba bilayer and pairing structure}
\label{sec:model}

We consider a two-dimensional Rashba bilayer whose individual layers lack inversion symmetry but are related by global inversion. The layer-resolved Rashba couplings therefore have opposite signs. Using the electron spinor $c_{\mathbf k}=(c_{\mathbf k,\uparrow,1},c_{\mathbf k,\uparrow,2},c_{\mathbf k,\downarrow,1},c_{\mathbf k,\downarrow,2})^T$, we write the normal-state Hamiltonian as $H_0=\sum_{\mathbf k}c_{\mathbf k}^\dagger h_{\mathbf k}c_{\mathbf k}$, where the Bloch Hamiltonian is
\begin{equation}
 h_{\mathbf k}=-\mu\sigma_0\eta_0+t_\perp\sigma_0\eta_x
 +v(k_y\sigma_x-k_x\sigma_y)\eta_z .
 \label{eq:normal-hamiltonian}
\end{equation}
The Pauli matrices $\sigma_{x,y,z}$ and $\eta_{x,y,z}$ act in spin and layer spaces, respectively, and products such as $\sigma_i\eta_j$ follow the spin $\otimes$ layer convention. A subscript $0$ denotes the identity in the corresponding space. The chemical potential $\mu$ sets the scalar term $\xi_0(k)=-\mu$, and $t_\perp\eta_x$ describes spin-conserving single-particle hopping between the layers. The eigenvalues $+1$ and $-1$ of $\eta_z$ on layers 1 and 2 give the Rashba coupling opposite signs, with $v>0$ in units of energy times length. In electron space, global inversion is represented by $I=\sigma_0\eta_x$, which exchanges the layers and satisfies $Ih_{\mathbf k}I^{-1}=h_{-\mathbf k}$. The linear Rashba term produces both the in-plane dispersion and the spin texture of this Dirac-like bilayer. The normal-state spectrum consists of two bands, $\varepsilon_\lambda(k)=-\mu+\lambda\sqrt{t_\perp^2+v^2k^2}$, each doubly degenerate owing to the combined action of global inversion and time-reversal symmetry. For $\mu>0$ and $|t_\perp|<\mu$, the $\lambda=+$ band crosses the Fermi level on the contour $t_\perp^2+v^2k_F^2=\mu^2$. The ratio $vk_F/\mu=\sqrt{1-t_\perp^2/\mu^2}$ measures the magnitude of the linear Rashba term on this contour relative to $\mu$. The Fermi velocity on this contour satisfies $\hbar v_F=v\sqrt{1-t_\perp^2/\mu^2}$. At zero hopping, $k_F=\mu/v$ and $\hbar v_F=v$. Since $\eta_x$ anticommutes with the layer matrix $\eta_z$ of the Rashba term, the layer-off-diagonal numerator of the normal-state resolvent is simply $t_\perp\sigma_0$. Spin-conserving hopping therefore gives an isotropic normal-state interlayer RKKY interaction~\cite{Shiranzaei2017}.

\begin{figure*}[t!]
\centering
\includegraphics{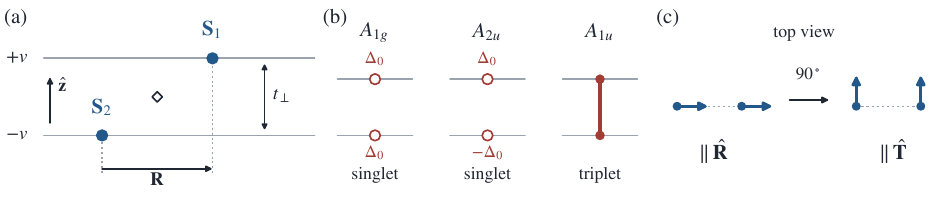}
\caption{(a) Magnetic moments on opposite layers with Rashba coefficients $+v$ and $-v$. The open diamond marks the inversion center. The in-plane displacement $\mathbf R$ points from site 2 to site 1. (b) Rings denote local intralayer singlet pairing with equal ($A_{1g}$) or opposite ($A_{2u}$) gap signs. The vertical line denotes an interlayer $S_z=0$ triplet at a common in-plane position ($A_{1u}$), antisymmetric under layer exchange. (c) Top view of the two parallel moments before and after a joint rotation from $\hat{\mathbf R}$ to $\hat{\mathbf T}=\hat{\mathbf z}\times\hat{\mathbf R}$ at fixed sites.}
\label{fig:mechanism}
\end{figure*}

For pairing state $\nu$, the gap matrix $\Delta_\nu$ acts in spin $\otimes$ layer space. In the Nambu basis $\Psi_{\mathbf k}=(c_{\mathbf k}^{T},c^\dagger_{-\mathbf k})^T$, the Bogoliubov-de Gennes Hamiltonian is
\begin{equation}
 H_\nu(\mathbf k)=
 \begin{pmatrix}
  h_{\mathbf k}&\Delta_\nu\\
  \Delta_\nu^\dagger&-h^T_{-\mathbf k}
 \end{pmatrix}.
 \label{eq:bdg-hamiltonian}
\end{equation}
We compare the magnetic response of the three mean-field states in Table~\ref{tab:pairing-states}, keeping their pairing amplitudes fixed at the same $\Delta_0$ as we vary $t_\perp$. The labels $g$ and $u$ denote even and odd parity under the global inversion that exchanges the two layers. All three pairing potentials are independent of in-plane momentum and hence local in the in-plane relative coordinate, but they differ in their spin and layer matrices. The $A_{1g}$ and $A_{2u}$ gap matrices are diagonal in layer space and differ only by the relative sign of their intralayer gaps. The $A_{1u}$ gap matrix is off-diagonal in layer space and describes local interlayer $S_z=0$ triplet pairing that is antisymmetric under layer exchange. An attractive interaction between electrons on opposite layers, distinct from single-particle interlayer hopping, can support the $A_{1u}$ pairing channel~\cite{Nakosai2012}. Figure~\ref{fig:mechanism} shows the layer structure of the three pairing potentials and the two parallel moment configurations used to probe them. At temperature $T$, the clean Green's function for pairing state $\nu$ is $G_0^\nu(\mathbf k,i\omega_n)=[i\omega_n-H_\nu(\mathbf k)]^{-1}$. Here $\omega_n=(2n+1)\pi T$ is a fermionic Matsubara frequency, with $k_{\rm B}=1$. We define its real-space form by $G_0^\nu(\mathbf r,i\omega_n)=\int d^2k\,e^{-i\mathbf k\cdot\mathbf r}[i\omega_n-H_\nu(\mathbf k)]^{-1}/(2\pi)^2$. In the full two-band Fourier integrals, a common smooth radial cutoff $\chi(k)$ suppresses contributions from large momenta in the continuum model (Appendix~\ref{app:green}). We omit the pairing label $\nu$ when no ambiguity arises.

\begin{table}[b]
\caption{Momentum-independent gap matrices and their layer structure.}
\label{tab:pairing-states}
\begin{ruledtabular}
\begin{tabular}{ccl}
irrep & gap matrix $\Delta_\nu$ & layer structure \\
$A_{1g}$ & $\Delta_0 i\sigma_y\eta_0$ & intralayer \\
$A_{2u}$ & $\Delta_0 i\sigma_y\eta_z$ & staggered intralayer \\
$A_{1u}$ & $\Delta_0\sigma_x\eta_y$ & antisymmetric interlayer
\end{tabular}
\end{ruledtabular}
\end{table}

\section{Multiple scattering and the two-impurity interaction}
\label{sec:interaction}

We place two dimensionless classical moments of equal length $|\mathbf S_1|=|\mathbf S_2|=S$ at positions $\mathbf r_1$ and $\mathbf r_2$ on layers 1 and 2, respectively. The two positions are related by global inversion, and their in-plane separation is $\mathbf R=\mathbf r_1-\mathbf r_2$ with $R=|\mathbf R|$. We take the local exchange coupling $J_{\rm K}$ to be the same at both sites. The operator $p_\ell=(\eta_0+\ell\eta_z)/2$ projects onto layer $\ell=\pm$. The impurity Hamiltonian is
\begin{equation}
 H_{\rm imp}=J_{\rm K}\sum_i c^\dagger(\mathbf r_i)
 (\mathbf S_i\cdot\boldsymbol\sigma)p_{\ell_i}c(\mathbf r_i) .
 \label{eq:impurity-hamiltonian}
\end{equation}
Here $\ell_1=+$ and $\ell_2=-$. The conventional factor of $1/2$ in the electron spin density is absorbed into $J_{\rm K}$, which has units of energy times area in the two-dimensional continuum normalization. In the same Nambu basis, the magnetic vertex at site $i$ is
\begin{equation}
 V_i=J_{\rm K}\sum_a S_i^a
 \begin{pmatrix}
  \sigma_ap_{\ell_i}&0\\
  0&-(\sigma_ap_{\ell_i})^T
 \end{pmatrix},
 \label{eq:physical-vertex}
\end{equation}
where the transpose and the minus sign in the hole block follow from fermionic anticommutation. We derive this Nambu representation directly from the electron bilinear $c^\dagger Uc$ in Appendix~\ref{app:interaction}. In Nambu space, the projector onto layer $\ell$ is $L_\ell=\operatorname{diag}(p_\ell,p_\ell^T)$, so $V_i=L_{\ell_i}V_iL_{\ell_i}$. The clean Green's function from layer 2 to layer 1 is therefore
\begin{equation}
 G_{0,+-}^\nu(\mathbf R,i\omega_n)=
 L_+G_0^\nu(\mathbf R,i\omega_n)L_- .
 \label{eq:interlayer-green}
\end{equation}
The reverse interlayer Green's function $G_{0,-+}^\nu(-\mathbf R,i\omega_n)$ is obtained by interchanging $L_+$ and $L_-$ and reversing $\mathbf R$.

Repeated scattering from impurity $i$ is summed by the single-site $T$ matrix
\begin{equation}
 T_i=V_i(1-G_{0,ii}V_i)^{-1} .
 \label{eq:single-tmatrix}
\end{equation}
Here $G_{0,ij}=G_0(\mathbf r_i-\mathbf r_j,i\omega_n)$ is the corresponding block of the full clean BdG Green's function. The $T$ matrix acts only on the impurity layer, $T_i=L_{\ell_i}T_iL_{\ell_i}$. Let $G_{ir'}=G(\mathbf r_i,\mathbf r')$ denote the Green's function dressed by both impurities and $G_{0,ir'}=G_0(\mathbf r_i-\mathbf r')$ its clean value. Dyson's equation in the two-site subspace then reads
\begin{equation}
 \begin{pmatrix}G_{1r'}\\G_{2r'}\end{pmatrix}
 =\begin{pmatrix}G_{0,1r'}\\G_{0,2r'}\end{pmatrix}
 +\begin{pmatrix}
  G_{0,11}V_1&G_{0,12}V_2\\
  G_{0,21}V_1&G_{0,22}V_2
 \end{pmatrix}
 \begin{pmatrix}G_{1r'}\\G_{2r'}\end{pmatrix}.
 \label{eq:two-site-dyson}
\end{equation}
The diagonal blocks resum repeated scattering at each impurity, while the off-diagonal blocks couple the two impurity sites.

For fixed moment orientations, the electronic free energy is $\Omega=\Omega_0+\Omega_1+\Omega_2+\Omega_{12}$, where $\Omega_0$ is the clean value and $\Omega_i$ is the shift due to impurity $i$ alone. Only scattering sequences that visit both sites contribute to the connected interaction $\Omega_{12}$. Subtracting the isolated-impurity contributions and using $T_i=L_{\ell_i}T_iL_{\ell_i}$ gives
\begin{equation}
 \Omega_{12}=-\frac{T}{2}\sum_n
 \ln\det[1-T_1G_{0,+-}T_2G_{0,-+}] .
 \label{eq:exact-interaction}
\end{equation}
The determinant is taken over the Nambu and spin degrees of freedom on layer 1. The prefactor $1/2$ compensates for Nambu doubling. Every connected scattering sequence contains both interlayer blocks. If $G_{0,+-}=0$, the interaction vanishes to all orders in $J_{\rm K}$ for a fixed mean-field host, even when each impurity binds a subgap state on its own layer. We derive Eq.~\eqref{eq:exact-interaction} by factorizing the two-site determinant in Appendix~\ref{app:interaction}.

Let $M_{a\ell}$ denote the coefficient of $J_{\rm K}S_i^a$ in Eq.~\eqref{eq:physical-vertex}. Expanding Eq.~\eqref{eq:exact-interaction} to second order in $J_{\rm K}$, we obtain $\Omega_{12}^{(2)}=\frac{T}{2}\sum_n \operatorname{Tr}(V_1G_{0,12}V_2G_{0,21})$. Defining $\Omega_{12}^{(2)}=\sum_{ab}S_1^aJ_{ab}^{\ell_1\ell_2}S_2^b$ yields
 \begin{align}
 &J_{ab}^{\ell_1\ell_2}(\mathbf R)\nonumber\\
 =&\frac{J_{\rm K}^2T}{2}\sum_n
 \operatorname{Tr}\!\bigl[M_{a\ell_1}G_0(\mathbf R,i\omega_n)
 M_{b\ell_2}G_0(-\mathbf R,i\omega_n)\bigr] .\label{eq:exchange-matrix}
\end{align}
We omit the layer superscript $+-$ on individual interlayer exchange components. Equation~\eqref{eq:exchange-matrix} is second order in $J_{\rm K}$ and uses the full $8\times8$ BdG Green's function, including both positive-energy quasiparticle branches. The single-band approximation used for the long-distance results in Sec.~\ref{sec:limits} projects this Green's function onto the normal-state band crossing the Fermi level.

To probe the in-plane anisotropy, we rotate the two parallel moments together, $\mathbf S_1=\mathbf S_2=S(\cos\varphi\,\hat{\mathbf R}+\sin\varphi\,\hat{\mathbf T})$, where $\hat{\mathbf R}=\mathbf R/R$ and $\hat{\mathbf T}=\hat{\mathbf z}\times\hat{\mathbf R}$. Rotational symmetry makes the isolated-impurity free energies independent of $\varphi$, and the exchange tensors in Sec.~\ref{sec:spin-exchange} have $J_{RT}=J_{TR}=0$ for all three states. With $\delta J_\nu=(J_{TT}-J_{RR})_\nu$, the change in the full second-order free energy relative to $\varphi=0$ is $S^2\delta J_\nu\sin^2\varphi$.

\section{Pairing selection rule and normal Green's functions}
\label{sec:selection}

At $t_\perp=0$, we compare the projected interlayer Green's functions of the three pairing states. In the reduced $4\times4$ Nambu $\otimes$ spin representation, $G_{0,+-}$ has the block form
\begin{equation}
 G_{0,+-}=\begin{pmatrix}
 G_{+-}^{ee}&F_{+-}\\
 \bar F_{+-}&G_{+-}^{hh}
 \end{pmatrix}.
 \label{eq:nambu-blocks}
\end{equation}
Here $F_{+-}$ and $\bar F_{+-}$ denote the two anomalous blocks of the interlayer Green's function $G_{0,+-}$. At $t_\perp=0$, the $A_{1g}$ and $A_{2u}$ Hamiltonians separate into independent layer subspaces. Their projected interlayer Green's functions vanish for every momentum and Matsubara frequency, so Eq.~\eqref{eq:exact-interaction} gives
\begin{equation}
 \left.\Omega_{12}^{\nu}\right|_{t_\perp=0}=0,
 \qquad \nu\in\{A_{1g},A_{2u}\} .
 \label{eq:exact-zero}
\end{equation}
This selection rule holds to all orders in $J_{\rm K}$ because it follows directly from the exact two-impurity determinant.

The matrix $\eta_y$ in the $A_{1u}$ pairing potential instead flips the layer index. With $e$ and $h$ denoting the electron and hole sectors, the $A_{1u}$ Hamiltonian at $t_\perp=0$ decomposes into the two Nambu subspaces $(e_+,h_-)$ and $(e_-,h_+)$. The resulting $A_{1u}$ anomalous interlayer block is
\begin{equation}
 F_{+-}(\mathbf k,i\omega_n)=\frac{i\Delta_0}{2}
 \sum_{\lambda=\pm}\frac{
 [\sigma_0+\lambda\hat{\mathbf g}_{\mathbf k}\cdot\boldsymbol\sigma]\sigma_x}
 {\omega_n^2+\xi_\lambda^2+\Delta_0^2} .
 \label{eq:interlayer-anomalous}
\end{equation}
Here $\mathbf g_{\mathbf k}=v(k_y,-k_x,0)$, $\hat{\mathbf g}_{\mathbf k}=\mathbf g_{\mathbf k}/|\mathbf g_{\mathbf k}|$, and $\xi_\lambda=-\mu+\lambda|\mathbf g_{\mathbf k}|$ is the zero-hopping limit of $\varepsilon_\lambda(k)$. The index $\lambda$ labels the normal-state band and equals the eigenvalue of $\hat{\mathbf g}_{\mathbf k}\cdot\boldsymbol\sigma$ on layer 1, while the degenerate state on layer 2 has eigenvalue $-\lambda$. The two Nambu-diagonal blocks vanish, whereas $F_{+-}$ and $\bar F_{+-}$ are nonzero.

At second order in $J_{\rm K}$, the interlayer static spin susceptibility of the clean bilayer determines the superconducting RKKY exchange tensor in Eq.~\eqref{eq:exchange-matrix}. Resolving the Nambu trace separates its normal and anomalous contributions. On the reduced $4\times4$ Nambu $\otimes$ spin space, the magnetic vertex is $m_a=\operatorname{diag}(\sigma_a,-\sigma_a^T)$, and the trace in Eq.~\eqref{eq:exchange-matrix} becomes
\begin{align}
 &\operatorname{tr}_4(m_aG_{0,+-}m_bG_{0,-+})
 \nonumber\\
 =&\operatorname{tr}_s(\sigma_aG_{+-}^{ee}\sigma_bG_{-+}^{ee})
 +\operatorname{tr}_s(\sigma_a^TG_{+-}^{hh}\sigma_b^TG_{-+}^{hh})
 \nonumber\\
 &-\operatorname{tr}_s(\sigma_aF_{+-}\sigma_b^T\bar F_{-+})
 -\operatorname{tr}_s(\sigma_a^T\bar F_{+-}\sigma_bF_{-+}).
 \label{eq:nambu-trace-decomposition}
\end{align}
Here $\operatorname{tr}_4$ and $\operatorname{tr}_s$ denote traces over Nambu $\otimes$ spin and spin, respectively. For $A_{1u}$ at $t_\perp=0$ the first two terms vanish, leaving the two anomalous contributions to the interlayer spin susceptibility.

At finite hopping the normal terms return. The unitary equivalence of the two odd-parity Hamiltonians at equal pairing amplitude was established in Ref.~\cite{Zhu2023}. Here we express it as $H_{A_{1u}}=W H_{A_{2u}}W^\dagger$ with $W=\operatorname{diag}(1_4,-i\sigma_z\eta_x)$, where $1_4$ is the spin and layer identity. This transformation leaves the electron block of the Green's function unchanged, and particle-hole symmetry gives the same equality for the hole block (Appendix~\ref{app:tensor}). Thus the two states have the same spectrum and the same normal contribution to the exchange at every hopping strength. At second order in $J_{\rm K}$, the difference in interlayer exchange comes entirely from the anomalous blocks.

\section{Interlayer exchange tensor}
\label{sec:spin-exchange}

\subsection{Zero interlayer hopping}

The anomalous spin matrix $F_{+-}$ can in general contain both singlet and triplet components. Its singlet coefficient is $\operatorname{tr}_s[F_{+-}(-i\sigma_y)]/2$. Writing $\hat{\mathbf k}=(\cos\theta,\sin\theta,0)$ and using $\hat{\mathbf g}_{\mathbf k}=(\sin\theta,-\cos\theta,0)$, right multiplication of Eq.~\eqref{eq:interlayer-anomalous} by $-i\sigma_y$ gives the spin numerator $i\sigma_z+\lambda\hat{\mathbf k}\cdot\boldsymbol\sigma$ for each normal-state band. This numerator is traceless, so the singlet coefficient vanishes. The $A_{1u}$ gap matrix fixes the out-of-plane spin structure, while its product with the helicity-dependent Rashba projector gives the component along $\hat{\mathbf k}$. Under the angular Fourier transform, the latter becomes radial and acquires the same overall phase $i$ as the out-of-plane term. Factoring out this common phase, we define $\mathbf f_n=A_n\hat{\mathbf z}-B_n\hat{\mathbf R}$ and write
\begin{equation}
 F_{+-}(\mathbf R,i\omega_n)=
 i[\mathbf f_n(\mathbf R)\cdot\boldsymbol\sigma]i\sigma_y .
 \label{eq:triplet-form}
\end{equation}
The unit vector $\hat{\mathbf z}$ is normal to the bilayer, and $\hat{\mathbf R}$ points from the second moment to the first. The radial integrals in Eqs.~\eqref{eq:A-radial} and~\eqref{eq:B-radial} include both $\lambda=\pm$ normal-state bands. For real $\Delta_0$, they show that $A_n$ and $B_n$ are real on the Matsubara axis. In the conventional decomposition $F=(\mathbf d\cdot\boldsymbol\sigma)i\sigma_y$, the corresponding triplet vector is $\mathbf d=i\mathbf f_n$.

For the even-frequency state in Eq.~\eqref{eq:interlayer-anomalous}, we set $F=F_{+-}(\mathbf R,i\omega_n)$ and $\mathbf f=\mathbf f_n(\mathbf R)$. Hermiticity gives $\bar F_{-+}(-\mathbf R,i\omega_n)=[F_{+-}(\mathbf R,-i\omega_n)]^\dagger$. Equation~\eqref{eq:interlayer-anomalous} is even in Matsubara frequency, so this block equals $F^\dagger$. Combining these relations with fermionic antisymmetry gives $F_{-+}(-\mathbf R,i\omega_n)=-F^T$ and $\bar F_{+-}(\mathbf R,i\omega_n)=-F^*$. The second anomalous trace in Eq.~\eqref{eq:nambu-trace-decomposition} is therefore the transpose of the first and has the same value. For real $\mathbf f$, their spin dependence follows from the Pauli-matrix identity
\begin{equation}
 -\operatorname{tr}_s(\sigma_aF\sigma_b^TF^\dagger)
 =2(2f_af_b-|\mathbf f|^2\delta_{ab}).
 \label{eq:triplet-pauli-identity}
\end{equation}
For $\mathbf S_1=\mathbf S_2=S\hat{\mathbf s}$, the isotropic term is independent of $\hat{\mathbf s}$. At each Matsubara frequency, the anisotropic contribution to the exchange energy is $4J_{\rm K}^2TS^2(\hat{\mathbf s}\cdot\mathbf f_n)^2\geq 0$. Since every $\mathbf f_n$ is perpendicular to $\hat{\mathbf T}$, this projection vanishes for transverse moments.

We use the orthonormal basis $(\hat{\mathbf R},\hat{\mathbf T},\hat{\mathbf z})$, where $\hat{\mathbf R}$ points along the impurity separation, $\hat{\mathbf T}=\hat{\mathbf z}\times\hat{\mathbf R}$ lies in the plane, and $\hat{\mathbf z}$ is normal to the bilayer. Substituting $\mathbf f_n=A_n\hat{\mathbf z}-B_n\hat{\mathbf R}$ into Eq.~\eqref{eq:triplet-pauli-identity} gives the exchange tensor in this basis. Its rows correspond to the components of $\mathbf S_1$ and its columns to those of $\mathbf S_2$:
\begin{equation}
 J_{A_{1u}}^{+-}(\mathbf R)=
 \begin{pmatrix}
  J_{RR}&0&J_{Rz}\\
  0&J_{TT}&0\\
  J_{zR}&0&J_{zz}
 \end{pmatrix} .
 \label{eq:bond-matrix}
\end{equation}
Equation~\eqref{eq:bond-matrix} gives the full two-band exchange tensor at $t_\perp=0$ to second order in $J_{\rm K}$. The transverse component is $J_{TT}=-Q$, where $Q=2J_{\rm K}^2T\sum_n(A_n^2+B_n^2)$ sets the overall scale of the pairing-mediated exchange. The radial and out-of-plane components obey $J_{zz}=-J_{RR}$, with $J_{zz}=2J_{\rm K}^2T\sum_n(A_n^2-B_n^2)$ set by the difference between their squared amplitudes. The off-diagonal components obey $J_{Rz}=J_{zR}$, with their common value $J_{Rz}=-4J_{\rm K}^2T\sum_nA_nB_n$ arising from interference between these components. Their equality identifies this term as symmetric anisotropic exchange. Midpoint inversion exchanges the two sites and enforces $J_{ab}^{+-}(\mathbf R)=J_{ba}^{+-}(\mathbf R)$, ruling out the antisymmetric Dzyaloshinskii-Moriya term allowed in a single Rashba layer~\cite{Imamura2004}. The exchange tensor has $\hat{\mathbf T}$ as a principal axis with eigenvalue $J_{TT}$. The other two principal axes lie in the $\hat{\mathbf R}$-$\hat{\mathbf z}$ plane and have eigenvalues $\pm\rho$, where $\rho=(J_{RR}^2+J_{Rz}^2)^{1/2}\le Q$. When $J_{Rz}\ne0$, these axes are rotated away from $\hat{\mathbf R}$ and $\hat{\mathbf z}$. For $Q>\rho$, the largest coupling in magnitude is $J_{TT}=-Q$. The isolated-impurity free energies are isotropic at zero hopping (Appendix~\ref{app:tensor}), so the two minima have both moments along $+\hat{\mathbf T}$ or both along $-\hat{\mathbf T}$.

\subsection{Finite interlayer hopping}
\label{sec:finite-hopping}

\begin{figure}[t]
\centering
\includegraphics[width=\columnwidth]{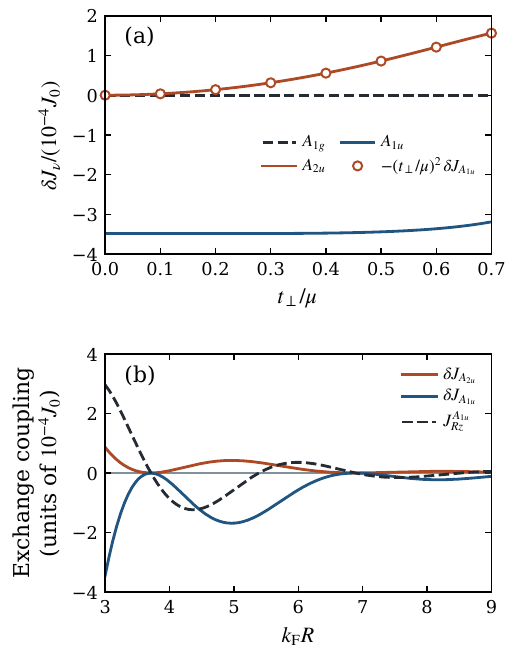}
\caption{Orientation dependence of the interlayer exchange from the two-band BdG Green's function. Energies are in units of $10^{-4}J_0$, where $J_0=J_{\rm K}^2 k_F^4/E_0$ and $E_0=\hbar v_F k_F$. (a) $\delta J_\nu$ as a function of $t_\perp/\mu$ at $k_FR=3$. Open symbols give $-(t_\perp/\mu)^2\delta J_{A_{1u}}$. (b) $\delta J_\nu$ and the $A_{1u}$ component $J_{Rz}$ as functions of distance at $t_\perp/\mu=0.5$. In both panels $k_F$ and $v_F$ are fixed, $\Delta_0/E_0=0.20$, and $T/E_0=0.05$. The ultraviolet cutoff is specified in Appendix~\ref{app:green}.}
\label{fig:finite-comparison}
\end{figure}

At finite hopping we evaluate the full second-order free energy change $S^2\delta J_\nu$ for the rotation from $\hat{\mathbf R}$ to $\hat{\mathbf T}$ defined in Sec.~\ref{sec:interaction}. In all three superconducting states, the opposite-layer normal blocks have the spin structure $G_{+-}^{ee}=g_e\sigma_0$ and $G_{+-}^{hh}=g_h\sigma_0$. They contribute only an isotropic exchange $J_{\rm N}\delta_{ab}$, with the same $J_{\rm N}$ in the two odd-parity states. The difference $\delta J_\nu$ thus measures the spin dependence of the anomalous interlayer Green's function.

For $A_{1g}$ pairing, the anomalous interlayer block is a spin singlet. Its contribution to the exchange is also isotropic, so $\delta J_{A_{1g}}=0$. In the $A_{2u}$ state, hopping between layers with opposite singlet pairing potentials induces an odd-frequency interlayer singlet with real amplitude $C_n$. The staggered Rashba coupling also generates an even-frequency triplet with its $\mathbf d$ vector along $\hat{\mathbf T}$. In real space their sum is $F_{+-}=-i[C_n\sigma_0+d_{T,n}(\hat{\mathbf T}\cdot\boldsymbol\sigma)]i\sigma_y$, where $d_{T,n}$ is real. The terms proportional to $C_n d_{T,n}$ cancel between the two anomalous traces in Eq.~\eqref{eq:nambu-trace-decomposition}. The singlet contributes equally along all three axes. The transverse triplet yields $J_{zz}=J_{RR}$, $J_{Rz}=0$, and
\begin{equation}
 \delta J_{A_{2u}}=4J_{\rm K}^2T\sum_n d_{T,n}^2(R)\geq 0 .
 \label{eq:staggered-orientation}
\end{equation}

For $A_{1u}$ pairing, the anomalous interlayer block remains a pure even-frequency triplet at finite hopping. The real vector $\mathbf f_n$ still takes the form $A_n\hat{\mathbf z}-B_n\hat{\mathbf R}$, with the two-band amplitudes evaluated in Appendix~\ref{app:tensor}. Including the normal contribution in the spin trace, we obtain the full second-order tensor
\begin{align}
 J_{ab}^{+-}(\mathbf R)={}&J_{\rm N}(R,T)\delta_{ab}
 \nonumber\\
 &+2J_{\rm K}^2T\sum_n
 \bigl(2f_{n,a}f_{n,b}-|\mathbf f_n|^2\delta_{ab}\bigr).
 \label{eq:finite-full-exchange-tensor}
\end{align}
Interference between the out-of-plane and radial amplitudes produces $J_{Rz}=J_{zR}=-4J_{\rm K}^2T\sum_nA_n B_n$. Only the radial amplitude distinguishes the two in-plane orientations,
\begin{equation}
 \delta J_{A_{1u}}=-4J_{\rm K}^2T\sum_n B_n^2(R)\leq 0 .
 \label{eq:interlayer-orientation}
\end{equation}
Thus, of the two parallel configurations, the radial one has lower energy in the $A_{2u}$ state and the transverse one in the $A_{1u}$ state whenever the corresponding triplet amplitude is nonzero. Table~\ref{tab:finite-comparison} summarizes these responses and their leading dependence on weak hopping. For the two intralayer states, each interlayer Green's function starts at $O(t_\perp)$, so the exchange vanishes quadratically as $t_\perp\to0$. Changing the sign of the electron operators on layer 2 reverses $t_\perp$ while leaving the magnetic vertices unchanged and each pairing potential invariant up to a global phase. The nonzero $A_{1u}$ exchange at $t_\perp=0$ therefore acquires its first correction at $O(t_\perp^2)$.

\begin{table*}[t]
\caption{Interlayer exchange in the full two-band model to second order in $J_{\rm K}$. The last column gives the leading order of the connected interlayer tensor in $\tilde t_\perp=t_\perp/\mu$. The transverse direction is $\hat{\mathbf T}=\hat{\mathbf z}\times\hat{\mathbf R}$.}
\label{tab:finite-comparison}
\begin{ruledtabular}
\begin{tabular}{llllc}
State & Interlayer anomalous spin structure & Tensor symmetry & $\delta J_\nu=J_{TT}-J_{RR}$ & Leading order \\
$A_{1g}$ & Even-frequency singlet & Isotropic & $0$ & $O(\tilde t_\perp^2)$ \\
$A_{2u}$ & Odd-frequency singlet, transverse triplet & Diagonal, $J_{RR}=J_{zz}$ & $\geq 0$ & $O(\tilde t_\perp^2)$ \\
$A_{1u}$ & Radial and out-of-plane triplet & $J_{Rz}=J_{zR}$, other off-diagonals zero & $\leq 0$ & $O(1)$
\end{tabular}
\end{ruledtabular}
\end{table*}

Interlayer hopping induces the transverse triplet amplitude in $A_{2u}$, whereas the radial triplet amplitude in $A_{1u}$ is already present at zero hopping. For equal pairing amplitudes, the two components share the radial integral $I_n(R)$ of Eq.~\eqref{eq:shared-radial-integral}, with $d_{T,n}=t_\perp I_n$ and $B_n=\mu I_n$, respectively. At each Matsubara frequency, rotating the in-plane triplet component of $A_{1u}$ by $\pi/2$ about $\hat{\mathbf z}$ and multiplying it by $t_\perp/\mu$ gives that of $A_{2u}$. The rotation interchanges the squared radial and transverse projections, reversing the sign of the energy change. The factor $t_\perp/\mu$ enters quadratically, so Eqs.~\eqref{eq:staggered-orientation} and~\eqref{eq:interlayer-orientation} give
\begin{equation}
 \delta J_{A_{2u}}=-\left(\frac{t_\perp}{\mu}\right)^2\delta J_{A_{1u}} .
 \label{eq:odd-orientation-ratio}
\end{equation}
In $B_n$ the factor $-\xi_0(k)=\mu$ is constant throughout the integral. To relate Eq.~\eqref{eq:odd-orientation-ratio} to superconducting fitness~\cite{Ramires2016,Ramires2018,Zhu2023}, we write $\widehat\Delta_\nu=\Delta_\nu/\Delta_0$ and $\mathcal C_\nu=h_{\mathbf k}\widehat\Delta_\nu-\widehat\Delta_\nu h_{-\mathbf k}^T$. The normalized fitness is $\mathfrak f_\nu(\mathbf k)=\operatorname{Tr}(\mathcal C_\nu^\dagger\mathcal C_\nu)/(4[\varepsilon_+(k)-\varepsilon_-(k)]^2)$, where the trace runs over the four spin and layer states. It measures the interband pairing weight. For either odd-parity state, $\mathfrak f_\nu(k)=t_\perp^2/(t_\perp^2+v^2k^2)$. On the Fermi contour $\mu$ is half the normal-state band splitting, so the common fitness is precisely the coefficient $(t_\perp/\mu)^2$ in Eq.~\eqref{eq:odd-orientation-ratio}. The two-band result in Eq.~\eqref{eq:odd-orientation-ratio} is exact in $t_\perp$ at order $J_{\rm K}^2$. At fixed nonzero $t_\perp/\mu$, $\delta J_{A_{2u}}(R)$ and $\delta J_{A_{1u}}(R)$ have the same distance dependence up to their relative sign and scale. As hopping varies, the common radial integral also changes through the quasiparticle energies in its denominator.

For each pairing state, we Fourier transform the Green's function $\left[i\omega_n-H_\nu(\mathbf k)\right]^{-1}$ to real space and evaluate the trace in Eq.~\eqref{eq:exchange-matrix} to obtain the curves in Fig.~\ref{fig:finite-comparison}(a). As we vary $t_\perp/\mu$, we adjust $\mu$ and $v$ to hold $k_F$ and $v_F$ fixed~\cite{Zhu2023}. The positive $A_{2u}$ curve coincides with the values predicted by Eq.~\eqref{eq:odd-orientation-ratio} from the independently calculated $A_{1u}$ curve. At $t_{\perp}/\mu=0.7$, the energy increase in $A_{2u}$ is 49\% of the energy decrease in $A_{1u}$ for the same rotation. In Fig.~\ref{fig:finite-comparison}(b), $J_{Rz}$ changes sign four times as the separation increases. The products $A_nB_n$ of the radial and out-of-plane triplet amplitudes can cancel in the Matsubara sum. By contrast, $\delta J_{A_{2u}}$ and $\delta J_{A_{1u}}$ cannot reverse sign because the squared amplitudes enter Eqs.~\eqref{eq:staggered-orientation} and~\eqref{eq:interlayer-orientation} with positive and negative coefficients, respectively. Even at the minima of $|\delta J_\nu|$ in Fig.~\ref{fig:finite-comparison}(b), rotating the moments from $\hat{\mathbf R}$ to $\hat{\mathbf T}$ raises the energy in $A_{2u}$ and lowers it in $A_{1u}$. A zero of either energy difference at finite hopping requires $I_n(R)$ to vanish at every Matsubara frequency.

For $A_{1u}$ the isotropic exchange $J_{\rm N}$ shifts the principal values of the connected exchange tensor to $J_{\rm N}-Q$ and $J_{\rm N}\pm\rho$, with $Q$ and $\rho$ calculated from the finite-hopping anomalous amplitudes in Appendix~\ref{app:tensor}. When $Q>\rho>0$, the larger of $|J_{\rm N}-Q|$ and $|J_{\rm N}+\rho|$ determines the minimum of $\Omega_{12}^{(2)}$. The connected interaction favors parallel alignment along $\hat{\mathbf T}$ for $2J_{\rm N}<Q-\rho$ and antiparallel alignment along the $+\rho$ axis of the anomalous tensor in the $\hat{\mathbf R}$-$\hat{\mathbf z}$ plane for $2J_{\rm N}>Q-\rho$. For moments free to tilt, the full orientation energy also includes the single-impurity contribution. Interband pairing induces an on-site odd-frequency triplet amplitude that contributes a local easy-axis energy $K_{\rm loc}(S_i^z)^2$ for each moment at the same order in $J_{\rm K}$ (Appendix~\ref{app:tensor}). Although this term vanishes for both in-plane configurations, at $k_FR=4$ for the parameters of Fig.~\ref{fig:finite-comparison}(b) it shifts the minimum for freely rotating moments from parallel along $\hat{\mathbf T}$ to antiparallel along a tilted axis in the $\hat{\mathbf R}$-$\hat{\mathbf z}$ plane.

\section{Long-distance exchange at zero interlayer hopping}
\label{sec:limits}

\begin{figure}[t]
\centering
\includegraphics[width=\columnwidth]{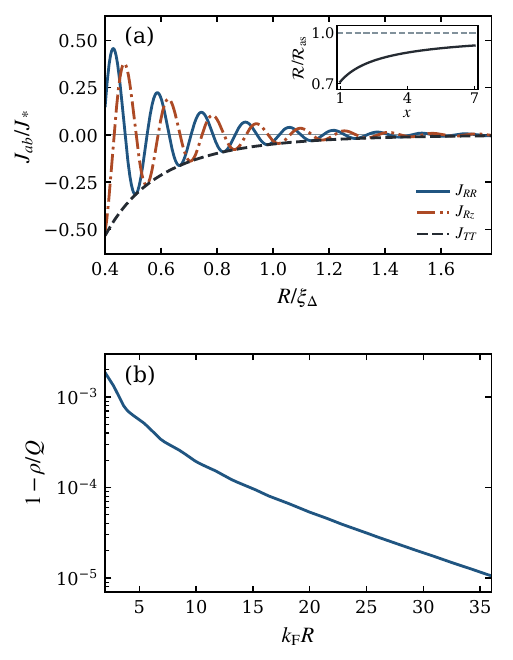}
\caption{Distance dependence of the $A_{1u}$ interlayer exchange at zero hopping. (a) Long-distance exchange components at $T=0$ and $k_F\xi_\Delta=20$, in units of $J_*=2J_{\rm K}^2N_0^2\Delta_0/(k_F\xi_\Delta)$. The radial and off-diagonal components oscillate within the common amplitude $J_{\rm ex}=|J_{TT}|$. The inset shows the ratio of $\mathcal R(x)=\operatorname{Ki}_1(x)/x$ to its large-distance asymptote $\mathcal R_{\rm as}(x)=\sqrt{\pi/2}\,x^{-3/2}e^{-x}$, where $x=2R/\xi_\Delta$. (b) Energy cost of confining both moments to the $\hat{\mathbf R}$-$\hat{\mathbf z}$ plane relative to the minimum-free-energy parallel transverse configuration, in units of $S^2Q$. The full two-band result uses $\Delta_0/\mu=0.05$, $T/\mu=0.01$, and the ultraviolet cutoff specified in Appendix~\ref{app:green}.}
\label{fig:exchange}
\end{figure}

At $t_\perp=0$ and $\Delta_0/\mu\ll1$, we project the full BdG Green's function onto the twofold-degenerate normal-state band that crosses the Fermi level and neglect the remote band. For $k_FR\gg1$, a stationary-phase expansion of this single-band Green's function fixes the relative weights of the radial and out-of-plane components of the anomalous Green's function through a common oscillation phase. Defining $\Phi_R=k_FR-\pi/4$ and $\mathbf n=\sin\Phi_R\hat{\mathbf R}-\cos\Phi_R\hat{\mathbf z}$, the real vector becomes $\mathbf f_n=-a_n\mathbf n$ to leading order, where $a_n>0$ is a Matsubara-dependent scalar. All Matsubara components are therefore collinear with $\mathbf n$, so the Matsubara sum determines only the positive scale $Q$. In this limit, $\rho=Q$. With $J_{\rm ex}=Q$, the leading long-distance tensor becomes
\begin{equation}
 J_{ab}^{+-}(\mathbf R)=
 J_{\rm ex}(R,T)[2n_a(\mathbf R)n_b(\mathbf R)-\delta_{ab}] .
 \label{eq:long-distance-tensor}
\end{equation}

The matrix $2\mathbf n\mathbf n^T-\mathbf 1$ rotates a vector by $\pi$ about $\mathbf n$. With $\widetilde{\mathbf S}_2=[2\mathbf n\mathbf n^T-\mathbf 1]\mathbf S_2$, the interaction takes the antiferromagnetic Heisenberg form $J_{\rm ex}\mathbf S_1\cdot\widetilde{\mathbf S}_2$. In this limit, the exchange tensor has eigenvalue $+J_{\rm ex}$ along $\mathbf n$ and $-J_{\rm ex}$ along $\hat{\mathbf T}$ and the direction in the $\hat{\mathbf R}$-$\hat{\mathbf z}$ plane perpendicular to $\mathbf n$. With increasing distance, $\Phi_R$ rotates the principal axis $\mathbf n$ in the $\hat{\mathbf R}$-$\hat{\mathbf z}$ plane. Figure~\ref{fig:exchange}(a) shows how this rotation changes $J_{RR}=-J_{\rm ex}\cos(2\Phi_R)$ and $J_{Rz}=-J_{\rm ex}\sin(2\Phi_R)$ with distance. The transverse component $J_{TT}=-J_{\rm ex}$ gives their common amplitude in magnitude, and $J_{zz}=-J_{RR}$.

For parallel in-plane moments, this yields $\delta J_{A_{1u}}=-2J_{\rm ex}\sin^2\Phi_R\leq 0$. Within this leading limit, the transverse orientation has lower energy than the radial one whenever $\sin\Phi_R\ne 0$. At $\sin\Phi_R=0$, $\mathbf n$ points along $\pm\hat{\mathbf z}$ and all parallel in-plane orientations are degenerate. If the two moments can rotate independently, the free energy is minimized when $\widetilde{\mathbf S}_2=-\mathbf S_1$. For the physical moments, this condition gives $\mathbf S_2=-[2\mathbf n\mathbf n^T-\mathbf 1]\mathbf S_1$ and leaves the direction of $\mathbf S_1$ arbitrary. The moments are antiparallel when $\mathbf S_1\parallel\mathbf n$, parallel when $\mathbf S_1\perp\mathbf n$, and otherwise noncollinear.

For the leading long-distance term we use a cutoff normalized to $\chi(k_F)=1$ and extend the linearized energy integral to the real line. Evaluating the angular integral by stationary phase gives $A_n\simeq a_n\cos\Phi_R$ and $B_n\simeq a_n\sin\Phi_R$, with $a_n=N_0[\pi/(2k_FR)]^{1/2}\exp[-\kappa_nR\Delta_0/(\hbar v_F)]/\kappa_n$. Here $v_F$ is the Fermi velocity of the band crossing the Fermi level, $N_0=k_F/(2\pi\hbar v_F)$ is the density of states per unit area for each member of this twofold-degenerate band, and $\kappa_n=(1+\omega_n^2/\Delta_0^2)^{1/2}$. The total normal-state density of states of this band is $2N_0$. For Matsubara components with $\kappa_n\Delta_0\ll\mu$, corrections from the energy dependence of the density of states enter at relative order $\kappa_n\Delta_0/\mu$. At the Fermi contour, the remote-band term in the momentum-space anomalous Green's function is smaller than the contribution from the band crossing the Fermi level by a factor of order $(\kappa_n\Delta_0/\mu)^2$. Subleading stationary-phase terms enter at relative order $(k_FR)^{-1}$. Away from the long-distance stationary-phase limit, $B_n/A_n$ depends on Matsubara frequency, so the vectors $\mathbf f_n$ generally point along different directions. At zero hopping, $K_{\rm loc}=0$. For the full two-band tensor, parallel transverse moments minimize the second-order orientational free energy, giving $-S^2Q$. With both moments confined to the $\hat{\mathbf R}$-$\hat{\mathbf z}$ plane, the minimum is $-S^2\rho$. Figure~\ref{fig:exchange}(b) shows the resulting free energy cost in units of $S^2Q$. The positive splitting in the figure lifts the leading-order degeneracy in favor of the two parallel transverse configurations, while the size of $1-\rho/Q$ depends on the high-momentum cutoff $\chi(k)$.

The same long-distance form of $F_{+-}$ also fixes the distance dependence of the interaction. Substituting $a_n$ into $Q$ yields the finite-temperature sum in Eq.~\eqref{eq:finite-temperature-range}. Near $T_c$, this sum gives $J_{\rm ex}(R,T)\propto\Delta_0^2(T)$ at fixed $R$. At zero temperature, $T\sum_n$ becomes $\int d\omega/(2\pi)$, and the substitution $\omega=\Delta_0\sinh u$ gives
\begin{equation}
 J_{\rm ex}(R,0)=\frac{J_{\rm K}^2N_0^2\Delta_0}{k_FR}
 \operatorname{Ki}_1\!\left(\frac{2R\Delta_0}{\hbar v_F}\right) .
 \label{eq:range-function}
\end{equation}
Here $\operatorname{Ki}_1$ is the Bickley function. Introducing the superconducting decay length $\xi_\Delta=\hbar v_F/\Delta_0$ and $x=2R/\xi_\Delta$, we obtain the positive dimensionless range function $\mathcal R(x)=\operatorname{Ki}_1(x)/x$. The inset of Fig.~\ref{fig:exchange}(a) shows its ratio to the large-$x$ asymptote $\mathcal R_{\rm as}(x)=\sqrt{\pi/2}\,x^{-3/2}e^{-x}$. For a fixed, spatially uniform pairing potential, the exchange decays as $R^{-3/2}e^{-2R/\xi_\Delta}$ at large $R$. The principal axis therefore rotates on the scale $k_F^{-1}$ within an exchange interaction whose exponential decay length is $\xi_\Delta/2$.

\section{Discussion}
\label{sec:discussion}

The opposite signs of the two rotation energy differences survive adding the same isotropic scalar kinetic energy to both layers. For example, a common parabolic kinetic energy replaces $-\mu$ in Eq.~\eqref{eq:normal-hamiltonian} by $\xi_0(k)=\hbar^2k^2/(2m)-\mu$. The normal interlayer blocks remain spin scalars and coincide for the two odd-parity states. The $A_{1g}$ exchange remains isotropic. For $A_{2u}$ the energy difference still measures the squared transverse triplet amplitude, and for $A_{1u}$ it measures the negative of the squared radial amplitude, summed over Matsubara frequencies. The distinction between their signs therefore persists. In the radial integral for $B_n$, however, the constant $\mu$ is replaced by $-\xi_0(k)$. The two amplitudes then sample momentum differently, and their ratio generally depends on distance. If both triplet amplitudes are dominated by a narrow shell about one Fermi contour, we can evaluate $\xi_0(k)$ at $k_F$ in the numerator. Away from cancellations of the leading term, this gives $\delta J_{A_{2u}}\simeq-\mathfrak f_\nu(k_F)\delta J_{A_{1u}}$, where either odd-parity state gives the same $\mathfrak f_\nu(k_F)$. When several contours contribute, their amplitudes add before squaring in Eqs.~\eqref{eq:staggered-orientation} and~\eqref{eq:interlayer-orientation}, so the ratio generally depends on all contributing contours. The constant fitness coefficient in Eq.~\eqref{eq:odd-orientation-ratio} follows from the dispersion of the Dirac bilayer.

The rotation of the moments also distinguishes different sources of superconducting RKKY exchange. In the spin-singlet superconductors studied in Refs.~\cite{Aristov1997,Galitski2002}, both the normal and anomalous Green's functions contribute to the exchange. In an unbiased normal Dirac film the exchange across the two surfaces is isotropic~\cite{Shiranzaei2017}, although within a single Rashba layer spin precession gives rise to twisted exchange~\cite{Imamura2004}. In the superconducting bilayer the two parallel in-plane configurations have the same isotropic exchange $J_{\rm N}$ from the normal blocks, and any local uniaxial term proportional to $(S_i^z)^2$ vanishes in both. Their energy difference therefore isolates the spin dependence of the interlayer anomalous Green's function in this model, though in-plane single-ion anisotropy or dipolar interactions can also contribute in a real material. At zero hopping the two anomalous blocks give the entire second-order $A_{1u}$ exchange. Nonlocal pairing can also mediate spin exchange between correlated quantum dots~\cite{Wojcik2019}, and spin-polarized triplet pairs can mediate a Dzyaloshinskii-Moriya interaction near an edge that breaks inversion symmetry~\cite{Ouassou2024}. In the bilayer the radial and out-of-plane triplet amplitudes instead couple the two spin directions through the symmetric component $J_{Rz}=J_{zR}$.

Whether local moments distinguish two pairing states depends on which electronic states the moments couple to. The equivalence of the clean odd-parity Hamiltonians in Sec.~\ref{sec:selection} can also be expressed as a rotation of the electron operators. This rotation mixes the two physical layers in the impurity vertex (Appendix~\ref{app:tensor}). Moments on fixed physical layers probe different anomalous spin amplitudes in the two states even though the normal Green's functions coincide. Impurity location likewise selects different orbital components of the scattering potential in layered multiorbital superconductors~\cite{Zinkl2022}. Two moments that couple preferentially to different orbitals or sublattices can probe the spin structure of the pairing between them when the corresponding vertices distinguish the two states. The energy cost of rotating two parallel moments on opposite layers can therefore differ between pairing states with identical quasiparticle spectra.

\begin{acknowledgments}
The author thanks Jiaxing Zhang, Siqi Shao, and Liu Yang for helpful discussions.
\end{acknowledgments}

\section*{Data Availability}

The numerical data and scripts used to generate Figs.~\ref{fig:finite-comparison} and~\ref{fig:exchange} are available from the author upon reasonable request.

\appendix

\section{Exact and single-band Green's functions}
\label{app:green}

The exact momentum-space Green's functions contain the full BdG spectrum. At $t_\perp=0$, the opposite-layer $A_{1u}$ block includes contributions from both normal-state bands and gives the scalar amplitudes entering the exchange tensor in Eq.~\eqref{eq:bond-matrix}. At finite $t_\perp$, the normal and anomalous opposite-layer $A_{1u}$ blocks give Eq.~\eqref{eq:finite-full-exchange-tensor}, as derived in Appendix~\ref{app:tensor}. The single-band approximation projects these Green's functions onto the normal-state band crossing the Fermi level and yields the long-distance zero-hopping expressions and the explicit weak-hopping kernels. We define $1_4=\sigma_0\eta_0$, $\gamma_1=\sigma_0\eta_x$, $\gamma_2=\sigma_0\eta_y$, $\gamma_3=\sigma_x\eta_z$, $\gamma_4=\sigma_y\eta_z$, and $\gamma_5=\sigma_z\eta_z$. The Pauli matrices $\tau_i$ act in particle-hole space. The normal-state Hamiltonian is then $h_{\mathbf k}=\epsilon_0 1_4+\epsilon_1\gamma_1+\epsilon_3\gamma_3+\epsilon_4\gamma_4$, with $\epsilon_0=-\mu$, $\epsilon_1=t_\perp$, $\epsilon_3=vk_y$, and $\epsilon_4=-vk_x$. The three BdG Hamiltonians are then
\begin{align}
 H_{A_{1g}}={}&\epsilon_0 1_4\tau_z+\epsilon_1\gamma_1\tau_z
 +\epsilon_3\gamma_3\tau_0+\epsilon_4\gamma_4\tau_z
 -\Delta_0 i\gamma_3\gamma_5\tau_y,
 \label{eq:gamma-h-a1g}\\
 H_{A_{1u}}={}&\epsilon_0 1_4\tau_z+\epsilon_1\gamma_1\tau_z
 +\epsilon_3\gamma_3\tau_0+\epsilon_4\gamma_4\tau_z
 +\Delta_0 i\gamma_1\gamma_3\tau_x,
 \label{eq:gamma-h-a1u}\\
 H_{A_{2u}}={}&\epsilon_0 1_4\tau_z+\epsilon_1\gamma_1\tau_z
 +\epsilon_3\gamma_3\tau_0+\epsilon_4\gamma_4\tau_z
 -\Delta_0\gamma_4\tau_y.
 \label{eq:gamma-h-a2u}
\end{align}
These Hamiltonians determine two positive-energy quasiparticle branches. With $|\boldsymbol\epsilon|^2=\epsilon_1^2+\epsilon_3^2+\epsilon_4^2$, the positive-energy $A_{1g}$ branches satisfy $E_{\pm,A_{1g}}^2=(|\epsilon_0|\pm|\boldsymbol\epsilon|)^2+\Delta_0^2$. For the $A_{1u}$ and $A_{2u}$ states, the positive-energy branches satisfy $E_{\pm,\nu}^2=\epsilon_0^2+|\boldsymbol\epsilon|^2+\Delta_0^2\pm2[\epsilon_0^2|\boldsymbol\epsilon|^2+\Delta_0^2\epsilon_1^2]^{1/2}$. The exact Matsubara Green's functions contain contributions from both positive-energy BdG branches:

\begin{widetext}
\begin{align}
 G_0^{A_{1g}}(\mathbf k,i\omega_n)={}&
 \frac{1}{(\omega_n^2+E_{-,A_{1g}}^2)(\omega_n^2+E_{+,A_{1g}}^2)}\times
 \nonumber\\
 &\Big\{-i\omega_n(\Delta_0^2+\epsilon_0^2+|\boldsymbol\epsilon|^2+\omega_n^2)1_4\tau_0
 \nonumber\\
 &\quad-\epsilon_0(\Delta_0^2+\epsilon_0^2-|\boldsymbol\epsilon|^2+\omega_n^2)1_4\tau_z
 +2i\omega_n\epsilon_0\epsilon_1\gamma_1\tau_0
 -\epsilon_1(\Delta_0^2-\epsilon_0^2+|\boldsymbol\epsilon|^2+\omega_n^2)\gamma_1\tau_z
 \nonumber\\
 &\quad-\epsilon_3(\Delta_0^2-\epsilon_0^2+|\boldsymbol\epsilon|^2+\omega_n^2)\gamma_3\tau_0
 +2i\omega_n\epsilon_0\epsilon_3\gamma_3\tau_z
 +2i\omega_n\epsilon_0\epsilon_4\gamma_4\tau_0
 \nonumber\\
 &\quad-\epsilon_4(\Delta_0^2-\epsilon_0^2+|\boldsymbol\epsilon|^2+\omega_n^2)\gamma_4\tau_z
 -2\Delta_0\epsilon_0\epsilon_3\gamma_5\tau_x
 +2\Delta_0\epsilon_0\epsilon_4 i\gamma_1\gamma_2\tau_y
 \nonumber\\
 &\quad+2\Delta_0\epsilon_0\epsilon_1 i\gamma_2\gamma_4\tau_y
 +\Delta_0(\Delta_0^2+\epsilon_0^2+|\boldsymbol\epsilon|^2+\omega_n^2)
 i\gamma_3\gamma_5\tau_y\Big\},
 \label{eq:full-green-a1g}\\
 G_0^{A_{1u}}(\mathbf k,i\omega_n)={}&
 \frac{1}{(\omega_n^2+E_{-,A_{1u}}^2)(\omega_n^2+E_{+,A_{1u}}^2)}\times
 \nonumber\\
 &\Big\{-i\omega_n(\Delta_0^2+\epsilon_0^2+|\boldsymbol\epsilon|^2+\omega_n^2)1_4\tau_0
 \nonumber\\
 &\quad-\epsilon_0(\Delta_0^2+\epsilon_0^2-|\boldsymbol\epsilon|^2+\omega_n^2)1_4\tau_z
 +2\Delta_0\epsilon_0\epsilon_3\gamma_1\tau_y
 +\epsilon_1(\Delta_0^2+\epsilon_0^2-|\boldsymbol\epsilon|^2-\omega_n^2)\gamma_1\tau_z
 \nonumber\\
 &\quad-\epsilon_3(\Delta_0^2-\epsilon_0^2+|\boldsymbol\epsilon|^2+\omega_n^2)\gamma_3\tau_0
 -2i\omega_n\Delta_0\epsilon_1\gamma_3\tau_y
 +2i\omega_n\epsilon_0\epsilon_3\gamma_3\tau_z
 +2i\omega_n\epsilon_0\epsilon_4\gamma_4\tau_0
 \nonumber\\
 &\quad-\epsilon_4(\Delta_0^2-\epsilon_0^2+|\boldsymbol\epsilon|^2+\omega_n^2)\gamma_4\tau_z
 +2i\omega_n\epsilon_0\epsilon_1\gamma_1\tau_0
 +2\Delta_0\epsilon_0\epsilon_4 i\gamma_2\gamma_5\tau_x
 \nonumber\\
 &\quad-2\Delta_0\epsilon_1\epsilon_4 i\gamma_3\gamma_4\tau_x
 -2\Delta_0\epsilon_1\epsilon_3 1_4\tau_y
 -\Delta_0(\Delta_0^2+\epsilon_0^2+|\boldsymbol\epsilon|^2+\omega_n^2
 -2\epsilon_1^2)i\gamma_1\gamma_3\tau_x\Big\},
 \label{eq:full-green-a1u}\\
 G_0^{A_{2u}}(\mathbf k,i\omega_n)={}&
 \frac{1}{(\omega_n^2+E_{-,A_{2u}}^2)(\omega_n^2+E_{+,A_{2u}}^2)}\times
 \nonumber\\
 &\Big\{-i\omega_n(\Delta_0^2+\epsilon_0^2+|\boldsymbol\epsilon|^2+\omega_n^2)1_4\tau_0
 \nonumber\\
 &\quad-2\Delta_0\epsilon_0\epsilon_4 1_4\tau_y
 -\epsilon_0(\Delta_0^2+\epsilon_0^2-|\boldsymbol\epsilon|^2+\omega_n^2)1_4\tau_z
 +2i\omega_n\epsilon_0\epsilon_1\gamma_1\tau_0
 \nonumber\\
 &\quad+2\Delta_0\epsilon_1\epsilon_4\gamma_1\tau_y
 +\epsilon_1(\Delta_0^2+\epsilon_0^2-|\boldsymbol\epsilon|^2-\omega_n^2)\gamma_1\tau_z
 -\epsilon_3(\Delta_0^2-\epsilon_0^2+|\boldsymbol\epsilon|^2+\omega_n^2)\gamma_3\tau_0
 \nonumber\\
 &\quad+2i\omega_n\epsilon_0\epsilon_3\gamma_3\tau_z
 +2i\omega_n\epsilon_0\epsilon_4\gamma_4\tau_0
 -\epsilon_4(\Delta_0^2-\epsilon_0^2+|\boldsymbol\epsilon|^2+\omega_n^2)\gamma_4\tau_z
 \nonumber\\
 &\quad+2i\omega_n\Delta_0\epsilon_1 i\gamma_1\gamma_4\tau_x
 -2\Delta_0\epsilon_1\epsilon_3 i\gamma_2\gamma_5\tau_x
 +2\Delta_0\epsilon_0\epsilon_3 i\gamma_3\gamma_4\tau_x
 \nonumber\\
 &\quad+\Delta_0(\Delta_0^2+\epsilon_0^2+|\boldsymbol\epsilon|^2+\omega_n^2
 -2\epsilon_1^2)\gamma_4\tau_y\Big\}.
 \label{eq:full-green-a2u}
\end{align}
\end{widetext}

At $t_\perp=0$, the $A_{1u}$ Hamiltonian separates into the Nambu subspaces $(e_+,h_-)$ and $(e_-,h_+)$, so its Green's function follows from two $4\times4$ blocks. We apply the auxiliary rotations $-i\sigma_x$ and $i\sigma_x$ to the hole spinors in $(e_+,h_-)$ and $(e_-,h_+)$, respectively. Both blocks then take the standard BCS form:
\begin{equation}
 H'_\pm=(-\mu\sigma_0\pm\mathbf g_{\mathbf k}\cdot\boldsymbol\sigma)\tau_z
 +\Delta_0\sigma_0\tau_x.
 \label{eq:sector-hamiltonians}
\end{equation}
Using the helicity projectors $P_\lambda=(\sigma_0+\lambda\hat{\mathbf g}_{\mathbf k}\cdot\boldsymbol\sigma)/2$, the Green's functions of the rotated blocks are
\begin{align}
 G'_+={}&-\sum_{\lambda=\pm}\frac{P_\lambda
 (i\omega_n\tau_0+\xi_\lambda\tau_z+\Delta_0\tau_x)}
 {\omega_n^2+\xi_\lambda^2+\Delta_0^2},
 \label{eq:sector-green-plus}\\
 G'_-={}&-\sum_{\lambda=\pm}\frac{P_{-\lambda}
 (i\omega_n\tau_0+\xi_\lambda\tau_z+\Delta_0\tau_x)}
 {\omega_n^2+\xi_\lambda^2+\Delta_0^2}.
 \label{eq:sector-green-minus}
\end{align}
We then undo the auxiliary rotations and return to the Nambu basis of Eq.~\eqref{eq:bdg-hamiltonian}. Equation~\eqref{eq:interlayer-anomalous} follows in the basis used by the magnetic vertex in Eq.~\eqref{eq:physical-vertex}. The anomalous block in the reverse layer direction is
\begin{equation}
 F_{-+}(\mathbf k,i\omega_n)=-i\Delta_0
 \sum_{\lambda=\pm}\frac{P_{-\lambda}(\mathbf k)\sigma_x}
 {\omega_n^2+\xi_\lambda^2+\Delta_0^2}.
 \label{eq:full-f-minusplus}
\end{equation}

The out-of-plane and radial triplet amplitudes determine the spin dependence of the pairing-mediated exchange. The expressions below include both $\lambda=\pm$ normal-state bands. With $D_\lambda=\omega_n^2+\xi_\lambda^2+\Delta_0^2$, Fourier transformation of Eq.~\eqref{eq:interlayer-anomalous} gives
\begin{align}
 A_n(R)={}&\Delta_0\int_0^\infty\frac{k\,dk}{2\pi}\,
 \chi(k)\frac{\omega_n^2+\Delta_0^2+\mu^2+v^2k^2}{D_+D_-}J_0(kR),
 \label{eq:A-radial}\\
 B_n(R)={}&\Delta_0\int_0^\infty\frac{k\,dk}{2\pi}\,
 \chi(k)\frac{2\mu vk}{D_+D_-}J_1(kR).
 \label{eq:B-radial}
\end{align}
Here $J_m$ is a Bessel function of the first kind. We use the same real, rotationally invariant ultraviolet regulator $\chi(k)$ for all pairing states and for both normal and anomalous blocks. For Figs.~\ref{fig:finite-comparison} and~\ref{fig:exchange}(b) we integrate to $10k_F$ with $\chi(k)=\exp[-(k/4k_F)^4]$. Both amplitudes are real on the Matsubara axis and enter $\mathbf f_n=A_n\hat{\mathbf z}-B_n\hat{\mathbf R}$.

For the scan in Fig.~\ref{fig:finite-comparison}(a) we hold $k_F$ and $v_F$ fixed by setting $\mu=E_0/(1-\tilde t_\perp^2)$, $t_\perp=\mu\tilde t_\perp$, and $v=\hbar v_F/\sqrt{1-\tilde t_\perp^2}$ at each $\tilde t_\perp=t_\perp/\mu$. We invert the $8\times8$ matrix $i\omega_n-H_\nu(\mathbf k)$ and perform the angular integral analytically. For Fig.~\ref{fig:finite-comparison} we use 248 Gauss-Legendre nodes for the radial integral and 128 pairs of positive and negative Matsubara frequencies. The tensor elements differ by less than $1.5\times10^{-12}J_0$ from those obtained with 168 nodes and 96 frequency pairs. Direct angular quadrature at $k_FR=3$ and $\tilde t_\perp=0.5$ agrees within $2\times10^{-12}J_0$ for all three states. For Fig.~\ref{fig:exchange}(b), increasing the radial grid from 416 to 608 nodes and the frequency sum from 160 to 224 pairs changes $1-\rho/Q$ by at most $3.51\times10^{-8}$ at the sampled separations. At the largest separation, $k_FR=36$, we find $1-\rho/Q=1.06\times10^{-5}$.

For $\mu>0$ and $|t_\perp|<\mu$, only the $\lambda=+$ normal-state band crosses the Fermi level. The lower positive-energy BdG branch $E_{-,\mathbf k}$ is adiabatically connected to this band, whereas $E_{+,\mathbf k}$ is associated with the remote $\lambda=-$ band. The contributions from the two BdG branches can be separated through
\begin{align}
 &\frac{1}{(\omega_n^2+E_-^2)(\omega_n^2+E_+^2)}
 \nonumber\\
 =&\frac{1}{E_+^2-E_-^2}
 \left(\frac{1}{\omega_n^2+E_-^2}-
 \frac{1}{\omega_n^2+E_+^2}\right).
 \label{eq:partial-fraction}
\end{align}
At $t_\perp=0$, $E_{-,\mathbf k}^2=\xi_+^2+\Delta_0^2$, so the low-energy poles arise from the BdG branch derived from the $\lambda=+$ normal-state band. We linearize the dispersion as $\xi=\hbar v_F(k-k_F)$ within an energy window of half-width $\Lambda\ll\mu-|t_\perp|$ about the Fermi level. We omit the remote poles at $\pm E_{+,\mathbf k}$ and use the leading intraband spectral weights at $\pm E_{-,\mathbf k}$. The expansion parameter $\max\{|\omega_n|,|\xi|,\Delta_0\}/(2\mu)$ sets the relative order of corrections to the matrix Green's function as a whole, with $2\mu$ the normal-state band splitting at $k_F$. The on-site odd-frequency triplet in $A_{1u}$ has zero intraband weight and acquires its leading contribution from interband pairing at finite hopping (Appendix~\ref{app:tensor}). Within this window the low-energy denominator reduces to $\omega_n^2+\xi^2+\Delta_{\rm eff}^2$, where $\Delta_{\rm eff}=\Delta_0$ for $A_{1g}$ and $\Delta_{\rm eff}=\Delta_0\sqrt{1-\tilde t_\perp^2}$ for $A_{1u}$ and $A_{2u}$. We approximate the density of states per member of this twofold-degenerate band by its Fermi-level value $N_0=N(0)$ and neglect band-curvature corrections.

After the single-band projection, the Fourier transform depends on the energy measured from the Fermi contour and the phase $k_FR$. We introduce the dimensionless variables $\widetilde\xi=\xi/\Delta_{\rm eff}$, $\widetilde\omega_n=\omega_n/\Delta_{\rm eff}$, $\kappa_n=\sqrt{1+\widetilde\omega_n^2}$, $\widetilde r=k_FR$, and $\widetilde\xi_\Delta=k_F\hbar v_F/\Delta_{\rm eff}$, and write $y_{\widetilde\xi}=\widetilde r(1+\widetilde\xi/\widetilde\xi_\Delta)$. The cutoff $\widetilde\Lambda=\Lambda/\Delta_{\rm eff}$ restricts the energy integral to the low-energy window around the Fermi level. The zeroth and first angular harmonics of this Fourier transform define four radial functions:
\begin{align}
 F_1={}&-\frac{N_0}{2}\int
 \frac{J_0(y_{\widetilde\xi})}
 {\widetilde\xi^2+\kappa_n^2}\,d\widetilde\xi,
 \label{eq:radial-f1}\\
 F_2={}&-\frac{iN_0}{2}\int
 \frac{J_1(y_{\widetilde\xi})}
 {\widetilde\xi^2+\kappa_n^2}\,d\widetilde\xi,
 \label{eq:radial-f2}\\
 F_3={}&-\frac{N_0}{2}\int
 \frac{\widetilde\xi J_0(y_{\widetilde\xi})}
 {\widetilde\xi^2+\kappa_n^2}\,d\widetilde\xi,
 \label{eq:radial-f3}\\
 F_4={}&\frac{iN_0\sqrt{1-\tilde t_\perp^2}}{2}\int
 \frac{\widetilde\xi J_1(y_{\widetilde\xi})}
 {\widetilde\xi^2+\kappa_n^2}\,d\widetilde\xi.
 \label{eq:radial-f4}
\end{align}
All four integrals run from $-\widetilde\Lambda$ to $+\widetilde\Lambda$. The functions $F_1$ and $F_3$ arise from the zeroth angular harmonic $J_0$, while $F_2$ and $F_4$ arise from the first harmonic $J_1$. The numerators of $F_3$ and $F_4$ contain an additional factor of $\widetilde\xi$. With $\phi$ denoting the azimuthal angle of $\mathbf R$, the real-space Green's functions in the single-band approximation are

\begin{widetext}
\begin{align}
 G_{0,{\rm low}}^{A_{1g}}={}&F_1\left[i\widetilde\omega_n
 (1_4+\tilde t_\perp\gamma_1)\tau_0
 -i(\gamma_3\gamma_5-\tilde t_\perp\gamma_2\gamma_4)\tau_y\right]
 \nonumber\\
 &+\sqrt{1-\tilde t_\perp^2}F_2
 \left\{\cos\phi(i\widetilde\omega_n\gamma_4\tau_0
 +i\gamma_1\gamma_2\tau_y)
 +\sin\phi(\gamma_5\tau_x-i\widetilde\omega_n\gamma_3\tau_z)\right\}
 \nonumber\\
 &+F_3(1_4+\tilde t_\perp\gamma_1)\tau_z
 +F_4(\sin\phi\,\gamma_3\tau_0-\cos\phi\,\gamma_4\tau_z),
 \label{eq:real-green-a1g}\\
 G_{0,{\rm low}}^{A_{1u}}={}&F_1\left[i\widetilde\omega_n
 (1_4+\tilde t_\perp\gamma_1)\tau_0
 +i\sqrt{1-\tilde t_\perp^2}\gamma_1\gamma_3\tau_x\right]
 \nonumber\\
 &+F_2\cos\phi\left[i\widetilde\omega_n
 \sqrt{1-\tilde t_\perp^2}\gamma_4\tau_0+i\gamma_2\gamma_5\tau_x
 +i\tilde t_\perp\gamma_3\gamma_4\tau_x\right]
 \nonumber\\
 &+F_2\sin\phi\left[-\tilde t_\perp1_4\tau_y-\gamma_1\tau_y
 -i\widetilde\omega_n\sqrt{1-\tilde t_\perp^2}\gamma_3\tau_z\right]
 +F_3(1_4+\tilde t_\perp\gamma_1)\tau_z
 \nonumber\\
 &+F_4(\sin\phi\,\gamma_3\tau_0-\cos\phi\,\gamma_4\tau_z),
 \label{eq:real-green-a1u}\\
 G_{0,{\rm low}}^{A_{2u}}={}&F_1\left[i\widetilde\omega_n
 (1_4+\tilde t_\perp\gamma_1)\tau_0
 -\sqrt{1-\tilde t_\perp^2}\gamma_4\tau_y\right]
 \nonumber\\
 &+F_2\cos\phi\left[-(1_4+\tilde t_\perp\gamma_1)\tau_y
 +i\widetilde\omega_n\sqrt{1-\tilde t_\perp^2}\gamma_4\tau_0\right]
 \nonumber\\
 &+F_2\sin\phi\left[-i\widetilde\omega_n
 \sqrt{1-\tilde t_\perp^2}\gamma_3\tau_z
 -i\tilde t_\perp\gamma_2\gamma_5\tau_x-i\gamma_3\gamma_4\tau_x\right]
 +F_3(1_4+\tilde t_\perp\gamma_1)\tau_z
 \nonumber\\
 &+F_4(\sin\phi\,\gamma_3\tau_0-\cos\phi\,\gamma_4\tau_z).
 \label{eq:real-green-a2u}
\end{align}
\end{widetext}
For $t_\perp=0$, projecting these expressions onto opposite layers removes the $F_3$ and $F_4$ terms together with the normal parts of the $F_1$ and $F_2$ terms, leaving only the anomalous $A_{1u}$ interlayer block. Within the single-band approximation, comparison with Eq.~\eqref{eq:triplet-form} gives $A_n=-F_1$ and $B_n=iF_2$.

\section{Two-impurity determinant and connected free energy}
\label{app:interaction}

Fermionic anticommutation gives the following Nambu representation of $c^\dagger Uc$:
\begin{equation}
 c^\dagger Uc=\frac12\Psi^\dagger
 \begin{pmatrix}U&0\\0&-U^T\end{pmatrix}\Psi
 +\frac12\operatorname{Tr}U.
 \label{eq:raw-nambu-lift}
\end{equation}
Since $\operatorname{Tr}U=0$ for a magnetic perturbation, the constant term vanishes. Taking $U=J_{\rm K}\mathbf S_i\cdot\boldsymbol\sigma p_{\ell_i}$ gives the vertex in Eq.~\eqref{eq:physical-vertex}.

To separate the isolated-impurity and connected contributions, we write the matrix in Dyson's equation in impurity-site space as
\begin{equation}
 D_s=
 \begin{pmatrix}
 1-G_{0,11}V_1&-G_{0,12}V_2\\
  -G_{0,21}V_1&1-G_{0,22}V_2
 \end{pmatrix}.
 \label{eq:two-site-kernel}
\end{equation}
The determinant factorizes as
\begin{align}
 \det D_s={}&\det(1-G_{0,11}V_1)\det(1-G_{0,22}V_2)
 \nonumber\\
 &\times\det(1-T_1G_{0,12}T_2G_{0,21}).
 \label{eq:two-site-factorization}
\end{align}
The first two factors generate the isolated-impurity shifts $\Omega_1$ and $\Omega_2$, including the local orientation energy derived in Appendix~\ref{app:tensor}. The last factor contains all connected scattering sequences that visit both impurities. Using $T_i=L_{\ell_i}T_iL_{\ell_i}$ restricts the propagators in this factor to the two interlayer blocks. Expanding the logarithm in Eq.~\eqref{eq:exact-interaction} to second order in $J_{\rm K}$ yields Eq.~\eqref{eq:exchange-matrix}.

\section{Exchange tensor, symmetry, and interlayer hopping}
\label{app:tensor}

At $t_\perp=0$, the tensor components in Sec.~\ref{sec:spin-exchange} obey the bound $\rho\le Q$. Since the two anomalous traces in Eq.~\eqref{eq:nambu-trace-decomposition} are equal, substituting $\mathbf f_n=A_n\hat{\mathbf z}-B_n\hat{\mathbf R}$ gives
\begin{align}
 Q={}&2J_{\rm K}^2T\sum_n(A_n^2+B_n^2),
 \label{eq:q-definition}\\
 J_{zz}={}&2J_{\rm K}^2T\sum_n(A_n^2-B_n^2),
 \label{eq:jzz-definition}\\
 J_{Rz}={}&-4J_{\rm K}^2T\sum_nA_nB_n.
 \label{eq:jrz-definition}
\end{align}
The remaining components satisfy $J_{TT}=-Q$, $J_{RR}=-J_{zz}$, and $J_{zR}=J_{Rz}$. These components combine as $J_{zz}+iJ_{Rz}=2J_{\rm K}^2T\sum_n(A_n-iB_n)^2$. The triangle inequality then gives $\rho\le Q$, where $\rho=(J_{RR}^2+J_{Rz}^2)^{1/2}$.

Let $J$ denote the symmetric matrix in Eq.~\eqref{eq:bond-matrix}. Fix $\mathbf S_1$ and take $|\mathbf S_1|=|\mathbf S_2|=S$. For $J\mathbf S_1\ne0$, minimizing over $\mathbf S_2$ gives $\mathbf S_2=-SJ\mathbf S_1/|J\mathbf S_1|$ and $E_{\min}(\mathbf S_1)=-S|J\mathbf S_1|$. If $J\mathbf S_1=0$, any $\mathbf S_2$ gives zero energy. Minimizing over $\mathbf S_1$ selects the largest singular value $Q$ and gives the global minimum $-QS^2$. For $Q>\rho$, the two moments align parallel along $\hat{\mathbf T}$. If $Q>0$ and $\rho=Q$, then $J/Q$ is a proper rotation. With $\mathbf S'_2=(J/Q)\mathbf S_2$, the Hamiltonian becomes $Q\mathbf S_1\cdot\mathbf S'_2$, and its minima obey $\mathbf S'_2=-\mathbf S_1$.

Global inversion fixes the symmetry of the exchange tensor for the inversion-related impurity geometry. In the electron sector, global inversion is represented by $I=\sigma_0\eta_x$. The gap matrices satisfy $I\Delta_\nu I^T=\pi_\nu\Delta_\nu$, where $\pi_{A_{1g}}=1$ and $\pi_{A_{1u}}=\pi_{A_{2u}}=-1$. The corresponding Nambu-space operator is $\mathcal I_\nu=\operatorname{diag}(I,\pi_\nu I^*)$ and obeys $\mathcal I_\nu H_\nu(\mathbf k)\mathcal I_\nu^\dagger=H_\nu(-\mathbf k)$. For identical local vertices at these positions, this symmetry and reciprocity enforce the symmetric relation $J_{ab}^{+-}(\mathbf R)=J_{ba}^{+-}(\mathbf R)$.

The equality of the clean normal Green's functions in the two odd-parity states follows directly in the physical layer basis. Let $U_h=-i\sigma_z\eta_x$ act on the hole sector. It commutes with $h^T_{-\mathbf k}$ and satisfies $\Delta_{A_{2u}}U_h^\dagger=\Delta_{A_{1u}}$. Thus $W=\operatorname{diag}(1_4,U_h)$ gives
\begin{equation}
 H_{A_{1u}}(\mathbf k)=W H_{A_{2u}}(\mathbf k)W^\dagger .
 \label{eq:odd-hamiltonian-unitary}
\end{equation}
The same relation holds for the two resolvents. Since $W$ acts as the identity on electrons, their full $4\times4$ electron blocks coincide at every $\mathbf k$ and $i\omega_n$. BdG particle-hole symmetry gives $G^{hh}(\mathbf k,i\omega_n)=-[G^{ee}(-\mathbf k,-i\omega_n)]^T$, so the hole blocks also coincide. The equivalent transformation of the electron operators is useful for following the magnetic vertices. With $U_e=\exp(i\pi\eta_x\sigma_z/4)$ and $\mathcal U=\operatorname{diag}(U_e,U_e^*)$, one has $H_{A_{2u}}=\mathcal U^\dagger H_{A_{1u}}\mathcal U$. This rotation sends the layer projector to $U_e^\dagger p_\pm U_e=(1\mp\eta_y\sigma_z)/2$. A magnetic moment coupled to one physical layer therefore acts on a different spin and layer combination after this rotation.

The same long-distance form of $F_{+-}$ that gives Eq.~\eqref{eq:range-function} also determines the interaction at finite temperature. Before taking the zero-temperature limit of the Matsubara sum, the range function is
\begin{equation}
 J_{\rm ex}(R,T)=\frac{\pi J_{\rm K}^2N_0^2T}{k_FR}
 \sum_n\frac{
 e^{-2\kappa_nR\Delta_0/(\hbar v_F)}}{\kappa_n^2}.
 \label{eq:finite-temperature-range}
\end{equation}
Near $T_c$, the leading contribution is proportional to $\Delta_0^2(T)$.

For finite interlayer hopping, the opposite-layer normal Green's functions in both odd-parity states are proportional to the spin identity. We write $G_{+-}^{ee}(\mathbf R,i\omega_n)=g_e(R,i\omega_n)\sigma_0$ and $G_{+-}^{hh}(\mathbf R,i\omega_n)=g_h(R,i\omega_n)\sigma_0$. With $\mathcal D_n(k)=(\omega_n^2+E_{-,A_{1u}}^2)(\omega_n^2+E_{+,A_{1u}}^2)$ and the same real regulator $\chi(k)$ as in Appendix~\ref{app:green}, the full Green's function gives
\begin{align}
 &g_e(R,i\omega_n)\nonumber\\
 =&t_\perp\int_0^\infty\frac{k\,dk}{2\pi}\,
 \frac{\chi(k)J_0(kR)}{\mathcal D_n(k)}
 \bigl(\Delta_0^2+\mu^2-t_\perp^2-v^2k^2
 \nonumber\\
 &\qquad-\omega_n^2-2i\omega_n\mu\bigr).
 \label{eq:finite-full-normal-scalar}
\end{align}
The hole amplitude is $g_h=-g_e^*$. The reverse normal Green's functions $G_{-+}^{ee}(-\mathbf R,i\omega_n)$ and $G_{-+}^{hh}(-\mathbf R,i\omega_n)$ have the same scalar amplitudes. Their contribution to the exchange tensor is $J_{\rm N}\delta_{ab}$, where
\begin{equation}
 J_{\rm N}(R,T)=J_{\rm K}^2T\sum_n\bigl[g_e^2(R,i\omega_n)+g_h^2(R,i\omega_n)\bigr].
 \label{eq:finite-full-normal-exchange}
\end{equation}
The relation between $g_e$ and $g_h$ makes $J_{\rm N}$ real.

For $A_{1g}$ the normal interlayer blocks are again spin scalars. Their electron amplitude follows from Eq.~\eqref{eq:finite-full-normal-scalar} by reversing the sign of $\Delta_0^2$ in the numerator and replacing the denominator by $\mathcal D_{n,g}(k)=(\omega_n^2+E_{-,A_{1g}}^2)(\omega_n^2+E_{+,A_{1g}}^2)$. Projection of the anomalous block onto opposite layers gives the even-frequency singlet
\begin{equation}
 F_{+-}^{A_{1g}}(\mathbf k,i\omega_n)(-i\sigma_y)
 =-\frac{2\Delta_0\mu t_\perp}{\mathcal D_{n,g}(k)}\sigma_0 .
 \label{eq:uniform-interlayer-singlet}
\end{equation}
Both normal and anomalous spin traces are proportional to $\delta_{ab}$ in this state.

The anomalous block of the full $A_{1u}$ Green's function satisfies
\begin{align}
 &F_{+-}(\mathbf k,i\omega_n)(-i\sigma_y)\nonumber\\
 =&\frac{\Delta_0}{\mathcal D_n(k)}
 \Bigl[i\bigl(\omega_n^2+\mu^2+v^2k^2+\Delta_0^2-t_\perp^2\bigr)\sigma_z
 \nonumber\\
 &\qquad+2\mu v\mathbf k\cdot\boldsymbol\sigma\Bigr].
 \label{eq:finite-full-triplet-block}
\end{align}
This expression is traceless and even in Matsubara frequency. The angular Fourier transform therefore gives Eq.~\eqref{eq:triplet-form} with the finite-hopping amplitudes
\begin{align}
 A_n(R)={}&\Delta_0\int_0^\infty\frac{k\,dk}{2\pi}\,
 \frac{\chi(k)J_0(kR)}{\mathcal D_n(k)}
 \nonumber\\
 &\times(\omega_n^2+\mu^2+v^2k^2+\Delta_0^2-t_\perp^2),
 \label{eq:finite-full-a-amplitude}\\
 B_n(R)={}&2\Delta_0\mu v\int_0^\infty\frac{k\,dk}{2\pi}\,
 \frac{\chi(k)k}{\mathcal D_n(k)}J_1(kR).
 \label{eq:finite-full-b-amplitude}
\end{align}
Both amplitudes are real. The reverse anomalous blocks obey $\bar F_{-+}(-\mathbf R,i\omega_n)=F_{+-}^\dagger(\mathbf R,i\omega_n)$ and $F_{-+}(-\mathbf R,i\omega_n)=-F_{+-}^T(\mathbf R,i\omega_n)$, so the Pauli trace in Eq.~\eqref{eq:triplet-pauli-identity} gives the anomalous contribution in Eq.~\eqref{eq:finite-full-exchange-tensor}. At $t_\perp=0$, $g_e=g_h=0$, and Eqs.~\eqref{eq:finite-full-a-amplitude} and~\eqref{eq:finite-full-b-amplitude} reduce to Eqs.~\eqref{eq:A-radial} and~\eqref{eq:B-radial}.

For $A_{2u}$ pairing, the opposite-layer anomalous block of the full Green's function is
\begin{align}
 &F_{+-}^{A_{2u}}(\mathbf k,i\omega_n)(-i\sigma_y)\nonumber\\
 =&-\frac{2\Delta_0 t_\perp}{\mathcal D_n(k)}
 \big[i\omega_n\sigma_0+v(k_y\sigma_x-k_x\sigma_y)\big].
 \label{eq:staggered-interlayer-block}
\end{align}
The spin-independent term is odd in frequency and even in momentum. Its angular integral contains $J_0(kR)$. The even-frequency term contains the Rashba factor $k_y\sigma_x-k_x\sigma_y=-k(\hat{\mathbf z}\times\hat{\mathbf k})\cdot\boldsymbol\sigma$. With the Fourier convention in Sec.~\ref{sec:model}, angular integration of $\hat{\mathbf k}$ gives $-iJ_1(kR)\hat{\mathbf R}$. Hence $F_{+-}^{A_{2u}}(-i\sigma_y)=-i(C_n\sigma_0+d_{T,n}\hat{\mathbf T}\cdot\boldsymbol\sigma)$ in real space, with $d_{T,n}=t_\perp I_n$ and
\begin{align}
 C_n(R)&=2\Delta_0t_\perp\omega_n\int_0^\infty\frac{k\,dk}{2\pi}
 \frac{\chi(k)J_0(kR)}{\mathcal D_n(k)},
 \label{eq:staggered-singlet-amplitude}\\
 I_n(R)&=2\Delta_0v\int_0^\infty\frac{k^2\,dk}{2\pi}
 \frac{\chi(k)J_1(kR)}{\mathcal D_n(k)}.
 \label{eq:shared-radial-integral}
\end{align}
All three amplitudes $C_n$, $d_{T,n}$, and $I_n$ are real. Equation~\eqref{eq:finite-full-b-amplitude} gives $B_n=\mu I_n$ for the same pairing amplitude and momentum regulator.

To evaluate the two anomalous traces, set $\widetilde F_\pm=F_{+-}^{A_{2u}}(\mathbf R,\pm i\omega_n)(-i\sigma_y)$. Hermiticity and fermionic antisymmetry give their sum, including the minus signs in Eq.~\eqref{eq:nambu-trace-decomposition}, as $\operatorname{tr}_s(\sigma_a\widetilde F_+\sigma_b\widetilde F_-^\dagger)+\operatorname{tr}_s(\sigma_a\widetilde F_-\sigma_b\widetilde F_+^\dagger)$. Reversing the frequency changes the sign of $C_n$ and preserves $d_{T,n}$. The two traces thus have opposite mixed terms and identical quadratic terms. Writing $\hat T_a$ for the components of $\hat{\mathbf T}$ gives the exchange tensor
\begin{align}
 (J_{ab}^{+-})_{A_{2u}}={}&J_{\rm N}\delta_{ab}+2J_{\rm K}^2T\sum_n
 \big[-C_n^2\delta_{ab}\nonumber\\
 &\hspace{24mm}+d_{T,n}^2(2\hat T_a\hat T_b-\delta_{ab})\big].
 \label{eq:staggered-exchange-tensor}
\end{align}
Subtracting the radial component from the transverse one yields Eq.~\eqref{eq:staggered-orientation}. For $A_{1u}$ the same subtraction in Eq.~\eqref{eq:finite-full-exchange-tensor} yields Eq.~\eqref{eq:interlayer-orientation}. The bound $\rho\leq Q$ continues to hold for the anomalous part of the $A_{1u}$ tensor with its finite-hopping amplitudes. The principal values of the connected $A_{1u}$ exchange tensor $J$ are $J_{\rm N}-Q$ and $J_{\rm N}\pm\rho$. For $Q>\rho>0$, $J_{\rm N}-\rho$ lies between the two extremes, whose magnitudes coincide at $2J_{\rm N}=Q-\rho$.

Equation~\eqref{eq:odd-hamiltonian-unitary} relates the anomalous blocks by $F_{++}^{A_{1u}}=F_{+-}^{A_{2u}}i\sigma_z$. At the impurity site $J_1(0)=0$, so only $C_n(0)$ in Eq.~\eqref{eq:staggered-singlet-amplitude} contributes. With $(i\sigma_y)(i\sigma_z)=-i\sigma_x$, the local block is $F_{++}^{A_{1u}}(\mathbf 0,i\omega_n)=-C_n(0)\sigma_x$, or $[-C_n(0)\sigma_z]i\sigma_y$ in triplet form. This odd-frequency triplet changes sign between layers. It vanishes at zero hopping and drops out of the leading single-band projection in Eq.~\eqref{eq:real-green-a1u}. For a moment at polar angle $\theta$ measured from $\hat{\mathbf z}$, the local determinant is $D_n(\theta)=\det(1-G_{0,ii}V_i)$. After projection onto the impurity layer, the normal blocks are spin scalars and the local anomalous blocks satisfy $\bar F_{\ell_i\ell_i}(\mathbf 0,i\omega_n)=-F_{\ell_i\ell_i}(\mathbf 0,i\omega_n)$. With the vertex of Eq.~\eqref{eq:physical-vertex} this gives
\begin{equation}
 D_n(\theta)-D_n(\pi/2)=4(J_{\rm K}S)^2 C_n(0)^2\cos^2\theta .
 \label{eq:local-angle-determinant}
\end{equation}
At finite hopping the subgap poles can therefore depend on the tilt of the moment. Expanding $-(T/2)\sum_n\ln D_n(\theta)$ to second order in $J_{\rm K}$ gives a local energy $K_{\rm loc}(S_i^z)^2$, with
\begin{equation}
 K_{\rm loc}=-2J_{\rm K}^2T\sum_n C_n(0)^2 .
 \label{eq:local-easy-axis}
\end{equation}
This coefficient is nonpositive, independent of $R$, and at fixed nonzero $T$ scales for small gaps as $J_{\rm K}^2\Delta_0^2$.

Up to an orientation-independent constant, the full second-order free energy is $\Omega_{\rm orient}^{(2)}=\mathbf S_1^T J\mathbf S_2+K_{\rm loc}[(S_1^z)^2+(S_2^z)^2]$. With $\mathbf S_\pm=(\mathbf S_1\pm\mathbf S_2)/\sqrt{2}$ and $P_z=\hat{\mathbf z}\hat{\mathbf z}^T$, the symmetry of $J$ gives
\begin{equation}
 \Omega_{\rm orient}^{(2)}
 =\frac12\sum_{s=\pm1}\mathbf S_s^T(sJ+2K_{\rm loc}P_z)\mathbf S_s .
 \label{eq:orientation-quadratic}
\end{equation}
Since $|\mathbf S_+|^2+|\mathbf S_-|^2=2S^2$, the minimum is
\begin{equation}
 \frac{\Omega_{\rm orient,min}^{(2)}}{S^2}
 =\min_{s=\pm1}\lambda_{\min}(sJ+2K_{\rm loc}P_z) .
 \label{eq:orientation-minimum}
\end{equation}
Parallel or antiparallel moments along the minimizing eigenvector attain the bound for $s=+1$ or $-1$, respectively.

The single-band Green's functions give explicit hopping-dependent kernels for all three pairing states. For each Matsubara frequency, we define the interlayer kernel
\begin{equation}
 K_{ab}^{+-}(\mathbf R,i\omega_n)=
 \operatorname{Tr}[M_{a+}G_0(\mathbf R,i\omega_n)
 M_{b-}G_0(-\mathbf R,i\omega_n)].
 \label{eq:k-definition}
\end{equation}
The exchange coefficients are $J_{ab}^{+-}=J_{\rm K}^2T\sum_nK_{ab}^{+-}/2$. We express the kernels in the $(\hat{\mathbf R},\hat{\mathbf T},\hat{\mathbf z})$ basis of the main text, where $\hat{\mathbf a}\otimes\hat{\mathbf b}$ denotes a dyadic product. Substituting the single-band Green's functions in Eqs.~\eqref{eq:real-green-a1g}-\eqref{eq:real-green-a2u} into Eq.~\eqref{eq:k-definition} before the stationary-phase expansion gives the expressions below. The $A_{1g}$ kernel is isotropic:
\begin{equation}
 \frac{K_{A_{1g}}^{+-}}{4}=\tilde t_\perp^2
 [(1-\widetilde\omega_n^2)F_1^2+F_3^2]1_3,
\label{eq:finite-a1g}
\end{equation}
where $1_3$ denotes the $3\times3$ identity. For $A_{1u}$, the kernel is
\begin{align}
 &\frac{K_{A_{1u}}^{+-}}{4}
 \nonumber\\
 =&[-(1-\tilde t_\perp^2+\tilde t_\perp^2\widetilde\omega_n^2)F_1^2-F_2^2
 +\tilde t_\perp^2F_3^2]\,\hat{\mathbf R}\otimes\hat{\mathbf R}
 \nonumber\\
 &+[-(1-\tilde t_\perp^2+\tilde t_\perp^2\widetilde\omega_n^2)F_1^2+F_2^2
 +\tilde t_\perp^2F_3^2]\,\hat{\mathbf T}\otimes\hat{\mathbf T}
 \nonumber\\
 &+[(1-\tilde t_\perp^2-\tilde t_\perp^2\widetilde\omega_n^2)F_1^2+F_2^2
 +\tilde t_\perp^2F_3^2]\,\hat{\mathbf z}\otimes\hat{\mathbf z}
 \nonumber\\
 &+2i\sqrt{1-\tilde t_\perp^2}F_1F_2
 (\hat{\mathbf R}\otimes\hat{\mathbf z}+\hat{\mathbf z}\otimes\hat{\mathbf R}).
 \label{eq:finite-a1u}
\end{align}
The $A_{1u}$ kernel remains nonzero at $t_\perp=0$, including the symmetric coupling between $\hat{\mathbf R}$ and $\hat{\mathbf z}$. The $A_{2u}$ result is diagonal,
\begin{align}
 \frac{K_{A_{2u}}^{+-}}{4}={}&\tilde t_\perp^2\Big\{
 (-\widetilde\omega_n^2F_1^2+F_2^2+F_3^2)
 \nonumber\\
 &\quad\times(\hat{\mathbf R}\otimes\hat{\mathbf R}
 +\hat{\mathbf z}\otimes\hat{\mathbf z})
 \nonumber\\
 &\quad+(-\widetilde\omega_n^2F_1^2-F_2^2+F_3^2)
 \hat{\mathbf T}\otimes\hat{\mathbf T}\Big\}.
 \label{eq:finite-a2u}
\end{align}
Since $F_1,F_3\in\mathbb R$ and $F_2\in i\mathbb R$, all three kernels are real. Within the second-order exchange tensor, the explicit prefactors show that the $A_{1g}$ and $A_{2u}$ exchanges begin at $O(\tilde t_\perp^2)$. The $A_{1u}$ kernel remains nonzero at $t_\perp=0$ and receives its leading hopping correction at the same order. The transverse minus radial terms in Eqs.~\eqref{eq:finite-a1u} and~\eqref{eq:finite-a2u} also satisfy Eq.~\eqref{eq:odd-orientation-ratio} after projection onto the band crossing the Fermi level.

\bibliography{references}

\end{document}